\documentclass[letterpaper]{article}
\usepackage{aaai2027}
\usepackage[hyphens]{url}
\usepackage{graphicx}
\usepackage{natbib}
\usepackage{caption}
\usepackage{booktabs}
\usepackage{amssymb}
\usepackage{multirow}
\usepackage{makecell}
\usepackage{array}
\usepackage{tabularx}
\usepackage{colortbl}

\definecolor{openbg1}{RGB}{222,226,245}
\definecolor{openbg2}{RGB}{228,231,247}
\definecolor{openbg3}{RGB}{234,236,249}
\definecolor{openbg4}{RGB}{240,241,251}
\definecolor{openbg5}{RGB}{246,246,253}
\definecolor{closedbg1}{RGB}{226,239,218}
\definecolor{closedbg2}{RGB}{236,245,231}
\definecolor{closedbg3}{RGB}{245,250,241}
\colorlet{openbg}{openbg1}
\colorlet{closedbg}{closedbg1}

\newcommand{\modelgroupgradient}{%
  \includegraphics[width=15.40cm,height=0.42cm]{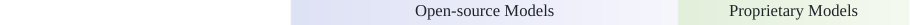}%
}
\definecolor{leftbg}{RGB}{245,245,245}
\newcolumntype{D}{>{\centering\arraybackslash}p{0.092\textwidth}}
\newcolumntype{M}{>{\centering\arraybackslash}p{0.178\textwidth}}
\newcolumntype{Y}{>{\centering\arraybackslash}X}

\title{HAVABench: A Fine-Grained Benchmark for Human-Centric Joint Audio-Video Generation}
\author{
Zijin Zhou\textsuperscript{\rm 1,\rm 2}\thanks{Email: 787796134@sjtu.edu.cn},
Zihan Jin\textsuperscript{\rm 3},
Yi Jiang\textsuperscript{\rm 2},
Yitian Tu\textsuperscript{\rm 4},\\
Jiadi Su\textsuperscript{\rm 1,\rm 5},
Ethan Chern\textsuperscript{\rm 1,\rm 2},
Pengfei Liu\textsuperscript{\rm 1,\rm 2}\thanks{Corresponding author. Email: pengfei@sjtu.edu.cn}
}
\affiliations{
\textsuperscript{\rm 1}Shanghai Innovation Institute, GAIR,
\textsuperscript{\rm 2}Shanghai Jiao Tong University\\
\textsuperscript{\rm 3}Tongji University,
\textsuperscript{\rm 4}Zhejiang University,
\textsuperscript{\rm 5}Fudan University
}

\begin{document}
\nocopyright
\maketitle
\raggedbottom

\begin{abstract}
Recent advances in joint audio-video generation have enabled models to synthesize compelling human-centric videos with speech, environmental sounds, and synchronized actions. Existing benchmarks have advanced evaluation, but their coverage is often shaped by available automatic metrics. Specialist evaluators provide useful quantitative signals, yet scalar outputs offer limited diagnostic detail, while broad dimensions such as realism or visual quality may not fully distinguish specific generation failures. We introduce \textbf{HAVABench}, a failure-driven, metric-first diagnostic benchmark for human-centric audio-video generation. Human experts first collect recurring failures and organize them into six modality-hierarchical dimensions and 20 fine-grained metrics. For each metric, we define what capability is tested and what evidence should be checked in the generated video. We then design generation prompts, evaluation questions, and evaluator routes from these definitions, producing over 1,300 video cases. Expert-constrained autoresearch refines the prompts and metric-specific questions on development generators without changing the expert-defined metrics. HAVABench also enforces modality-isolated evaluation: audio metrics use audio only, video metrics use muted video, and cross-modal metrics use both. MLLMs provide scores and explanations, while specialist models provide complementary measurements. Experiments across representative generators reveal distinct failure profiles and metric-dependent ranking changes that aggregate scores cannot show.
\end{abstract}

\begin{links}
    \link{Code}{https://github.com/zijinzhou2005/HAVABench}
\end{links}

\section{Introduction}
\label{sec:intro}

Recent open-source and proprietary generators can jointly synthesize visual
motion, speech, sound effects, and music
~\cite{low2025ovi,hacohen2026ltx2,google2026veo}. Human-centric clips are a
prominent use case, and simple outputs can already appear convincing. Harder
requests remain unreliable: voices acquire the wrong timbre, sounds drift from
their actions, people or objects deform, and complex interactions lose speakers,
turns, or ordered events. Evaluation therefore needs to identify \emph{which}
capability failed, not only whether a clip looks realistic overall.

\begin{figure}[t]
\centering
\includegraphics[width=0.80\columnwidth]{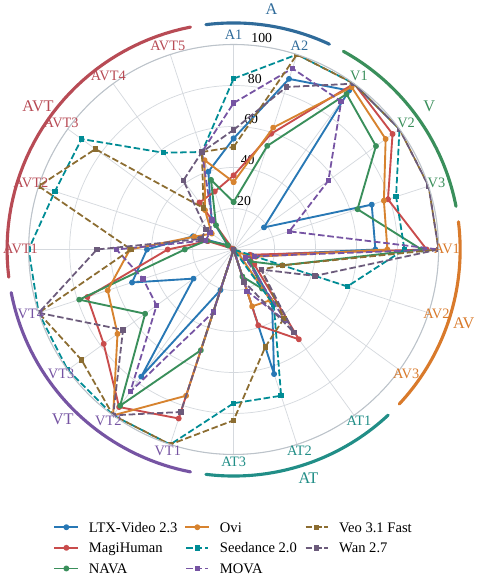}
\caption{\textbf{Metric-level generator profiles.} Twenty axes reveal
differences hidden by dimension averages. Solid curves denote full-suite
evaluations; dashed curves denote model-compatible extension subsets,
including MOVA and the proprietary systems.}
\label{fig:model_profiles}
\end{figure}

\begin{figure*}[t]
\centering
\includegraphics[width=\textwidth]{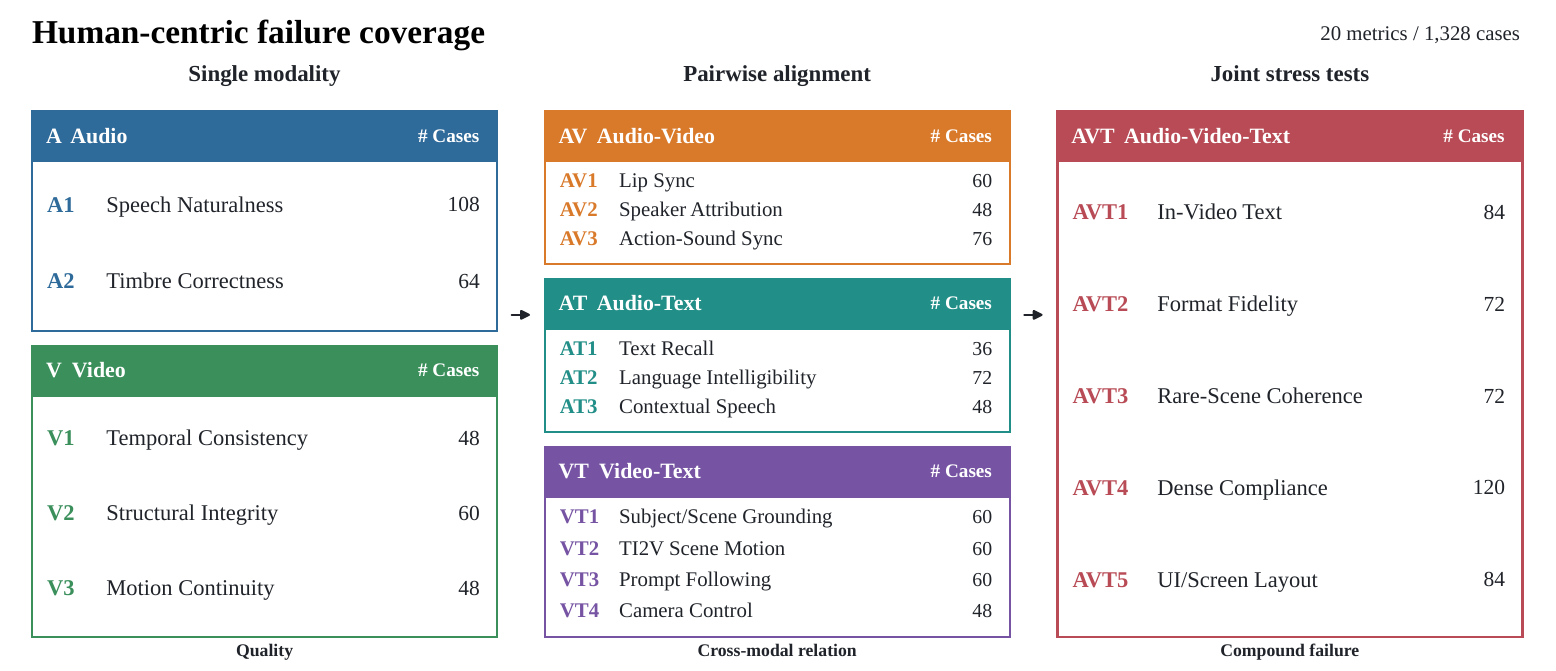}
\caption{\textbf{Failure coverage in HAVABench.} Twenty metrics are organized
by the evidence relation they test: single-modality quality, pairwise
alignment, and joint audio-video-text stress tests. Numbers denote prompts per
metric and sum to 1,328.}
\label{fig:havabench_overview}
\end{figure*}

Existing benchmarks have made video and audio-video evaluation substantially
more systematic by separating perceptual quality from semantic alignment and
adding tests for synchronization and instruction following
~\cite{huang2023vbench,hua2025vabench,yang2026avbench}. Two gaps remain. First,
coverage is often constrained by available automatic evaluators, so distinct
human-centric failures are grouped under broad labels and difficult cases are
omitted. Second, evaluation is not always diagnostically transparent: a
specialist scalar can be precise but narrow, whereas a generic MLLM may overlook
timing, speaker identity, or small structural errors. Without the observed
evidence and decision rule, a score offers limited guidance for improving the
generator.

We introduce \textbf{HAVABench}, a diagnostic benchmark with six
modality-based dimensions and 20 fine-grained metrics, summarized in
Figure~\ref{fig:havabench_overview}. The name abbreviates \emph{Human-Centric
Audio--Video Alignment Benchmark}, emphasizing human-centered content
and alignment both within and across modalities. HAVABench is built from
recurring failures: experts first identify a failure and the evidence needed
to observe it, then construct prompts and questions that directly test that
capability. The resulting 1,328 cases cover text-to-video and
image-conditioned generation.

HAVABench has three main features. First, prompts, questions, and routes start
from the same observed failure. Second, expert-supervised evaluator search and
calibration compares MLLM judges, specialist tools, evaluator prompts,
parameters, and gates on development outputs; human review accepts only
revisions that preserve the metric. Third, evaluation is transparent and modality-isolated: audio metrics
use audio only, video metrics use muted video, and cross-modal metrics receive
only the required modalities. We run the full suite on reproducible open-source
systems and balanced model-compatible subsets on proprietary systems. Beyond
rankings, the resulting profiles support architecture- and data-oriented
hypotheses for generator improvement and expose recurring limitations of
multimodal evaluators; detailed observations are reported in the supplement.

\noindent\textbf{Contributions.}
\begin{itemize}
    \item We introduce a failure-derived decomposition of 20 metrics, each
    fixing the capability tested, the observable evidence, and the permitted
    modalities before any evaluator is chosen, instantiated as 1,328 targeted
    audio-video cases.
    \item We develop an expert-supervised construction protocol that keeps
    those metric definitions fixed while prompts, questions, and evaluator
    routes are searched and validated on development generators.
    \item We provide modality-isolated, premise-gated evaluation semantics with
    released per-decision traces, and diagnostic generator profiles that expose
    failures aggregate scores hide.
\end{itemize}

\begin{table*}[t]
\centering
\caption{\textbf{HAVABench metrics and evaluator routes.} Qwen3-Omni-30B-A3B
is the common baseline. Frozen routes use it for audio/general multimodal
evidence and Qwen3.5-35B-A3B for high-resolution visual evidence
~\cite{xu2025qwen3omni,qwen2026qwen35}. In AVT
routes, Qwen3.5 judges visual-temporal semantics while ASR, OCR, language, and
audio-event tools provide structured nonvisual evidence. Specialists
may define a primary decision, establish a gate, or provide diagnostics; their
scores are never indiscriminately averaged. A dash means that the frozen final
decision does not use an MLLM observation.}
\label{tab:metric_taxonomy}
\begingroup
\scriptsize
\setlength{\tabcolsep}{2.5pt}
\renewcommand{\arraystretch}{1.04}
\begin{tabularx}{\textwidth}{@{}c >{\raggedright\arraybackslash}p{2.7cm}
>{\raggedright\arraybackslash}X c
>{\raggedright\arraybackslash}p{4.55cm}@{}}
\toprule
\textbf{Dim.} & \textbf{Metric} & \textbf{Capability and observable failure} &
\textbf{MLLM} & \textbf{Specialist model/tool and role} \\
\midrule
A & A1 Speech Naturalness &
Whether foreground speech stays intelligible and human-like in articulation,
prosody, pacing, and continuity, without severe acoustic artifacts. &
Omni & Qwen3-ASR, DNSMOS, and NISQA: speech gate and quality evidence. \\
A & A2 Timbre Correctness &
Whether the requested voice, instrument, animal, or material source has the
right identity, remains stable, and is not replaced by competing audio. &
Omni & CLAP and acoustic event/leakage checks: target-source hard gates. \\
\midrule
V & V1 Temporal Consistency &
Whether identity, clothing, props, lighting, and scene anchors persist through
pose changes and occlusion without drifting, duplicating, or disappearing. &
3.5 & InsightFace on valid face tracks: auxiliary identity consistency. \\
V & V2 Structural Integrity &
Whether faces, hands, bodies, objects, and contact regions remain plausible
without melting, penetration, tearing, ghosting, or local corruption. &
3.5 & Region-level artifact and landmark diagnostics: candidate defect evidence. \\
V & V3 Motion Continuity &
Whether the requested action is completed through smooth, physically plausible
transitions without freezing, looping, jumping, sliding, or teleporting. &
3.5 & Optical flow, freeze, jump, and loop diagnostics: phase evidence. \\
\midrule
AV & AV1 Lip Sync &
Whether mouth motion starts, pauses, and ends with speech at both global and
local time scales, including side views and partial occlusion. &
-- & SyncNet, VAD, face tracking, and ASR timestamps: primary timing evidence. \\
AV & AV2 Speaker Attribution &
Whether each voice belongs to the correct visible person and requested turns,
interruptions, pauses, and silent-listener behavior occur in order. &
Omni & Light-ASD, diarization, face tracks, and ASR: per-turn binding gates. \\
AV & AV3 Action-Sound Sync &
Whether every requested action and sound exists, comes from the right source,
and matches in onset, count, order, rhythm, and duration. &
3.5 & Temporal CLAP and onset/peak detection: event identity and timing gates. \\
\midrule
AT & AT1 Text Recall &
Whether the generated speech reproduces required words, names, numbers, and
ordered instructions exactly, without omission, substitution, or reordering. &
-- & Whisper and Qwen3-ASR with deterministic matching: primary lexical decision. \\
AT & AT2 Language Intelligibility &
Whether speech uses the requested language or accent and remains understandable
under changes in speaking rate, emotion, and background conditions. &
Omni & Whisper and Qwen3-ASR: language and recoverability gates. \\
AT & AT3 Contextual Speech &
Whether unconstrained speech contains concrete scenario-relevant content,
fits the speaker's role, and avoids generic filler, repetition, or prompt reading. &
3.5 & Qwen3-ASR transcript: scenario, leakage, and completeness evidence. \\
\midrule
VT & VT1 Subject/Scene Grounding &
Whether the requested person, role, appearance, props, actions, and setting are
visibly realized rather than replaced by a generic but plausible scene. &
3.5 & Conditional object detection for explicitly named anchors. \\
VT & VT2 TI2V Scene Motion &
Whether a reference image is preserved while the requested subject and scene
motion actually occurs, remains continuous, and reaches the intended state. &
3.5 & Reference comparison and subject-versus-camera flow: motion gates. \\
VT & VT3 Prompt Following &
Whether all required entities, attributes, actions, spatial relations, and
temporal order are visibly executed without generic simplification. &
Omni & Conditional object detection for explicit named items only. \\
VT & VT4 Camera Control &
Whether the requested camera path, direction, timing, framing, and endpoint are
followed while subjects and spatial anchors remain coherent. &
3.5 & Homography, parallax, and optical flow: camera-versus-subject evidence. \\
\midrule
AVT & AVT1 In-Video Text &
Whether required text is present, exact, readable, correctly placed, temporally
stable, and consistent with the surrounding action and speech. &
3.5 & High-resolution transcription, OCR positive evidence, and ASR: text gates. \\
AVT & AVT2 Format Fidelity &
Whether the output preserves the requested program identity, layout, shot
sequence, pacing, information flow, and characteristic script style. &
3.5 & ASR and OCR when the requested format requires speech or exact text. \\
AVT & AVT3 Rare-Scene Coherence &
Whether an uncommon or fictional premise is actually realized and remains
internally consistent across setting, action, sound, and speech. &
3.5 & ASR and audio-event evidence: required cross-modal premise gates. \\
AVT & AVT4 Dense Compliance &
Whether all atomic visual, speech, sound, text, camera, and timeline constraints
in a dense request are jointly satisfied in the required order. &
3.5 & ASR, high-resolution text verification, and OCR: conditional gates. \\
AVT & AVT5 UI/Screen Layout &
Whether the requested interface type, regions, controls, overlays, labels, and
human-screen interaction are recognizable and stable over time. &
3.5 & High-resolution UI transcription and OCR positive evidence: layout/text gates. \\
\bottomrule
\end{tabularx}
\endgroup
\end{table*}

\begin{figure*}[t]
\centering
\includegraphics[width=\textwidth]{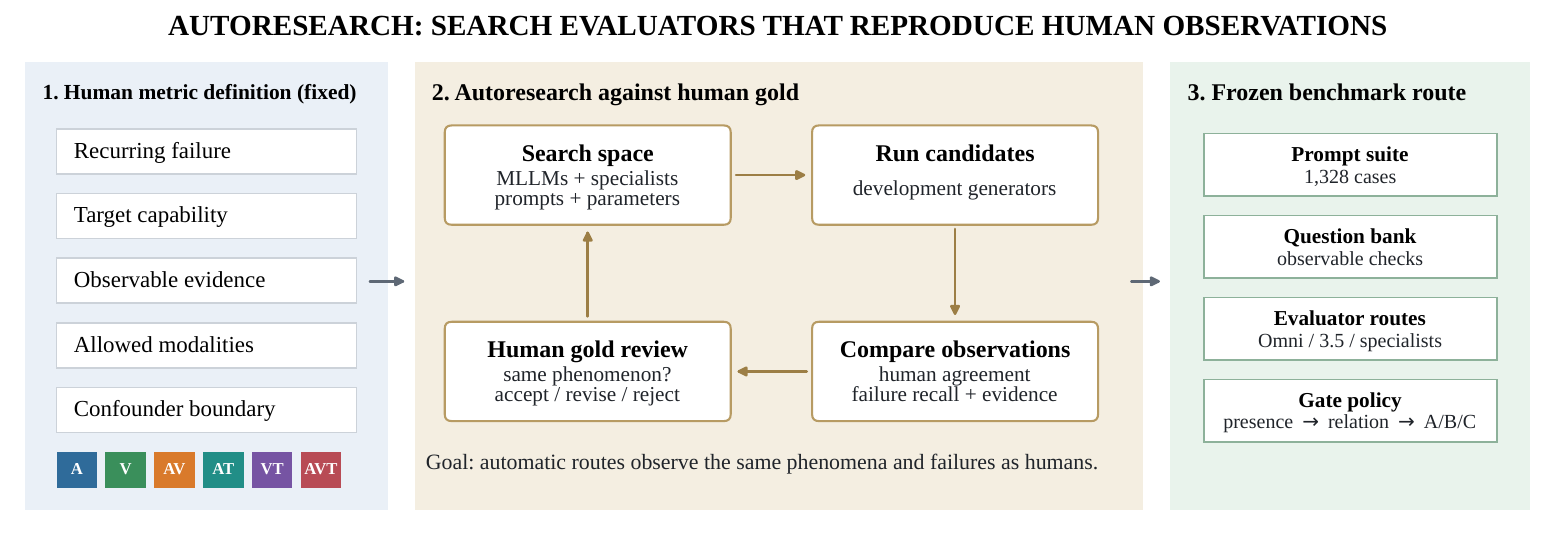}
\caption{\textbf{Expert-supervised evaluator search and calibration.} Experts
freeze each metric and provide partial gold observations; an agent searches
evaluator components against human supervision, after which the selected route
and A/B/C policy are frozen for benchmark scoring.}
\label{fig:autoresearch}
\end{figure*}

\section{Related Work}
\label{sec:related}

\paragraph{Joint audio-video generation.}
Joint generation has moved from silent clips with post-hoc sound toward native
audio-video synthesis. Open systems study dual-stream alignment, unified
representations, and human-specialized generation
~\cite{weng2025mtv,zhang2025uniavgen,huang2025jova,liu2025javisdit,liu2026javisditpp,yu2026mova,ji2026nava,chern2026magihuman};
proprietary systems add dialogue, multimodal references, and multi-shot control
~\cite{openai2025sora2,bytedance2026seedance2}. These advances make identity,
speech, turn-taking, and interaction central failure modes rather than optional
quality details~\cite{zhou2026mtavgbench,li2026mtavgbench2}.

\paragraph{Video and audio-video evaluation.}
Video benchmarks progressively decompose overall quality into motion,
compositionality, preference, and physical plausibility
~\cite{liu2024evalcrafter,sun2025t2vcompbench,han2025videobench,ling2025vmbench,motamed2025physicsiq}.
Audio-video benchmarks add audio quality, sounding-scene relevance, long-form
behavior, and semantic or temporal synchronization. VABench emphasizes broad
audio-video capability coverage~\cite{hua2025vabench}; T2AV-Compass organizes a
unified evaluation suite~\cite{cao2025t2avcompass}; AVBench aligns automated
evaluation with human judgments~\cite{yang2026avbench}; and AVGen-Bench uses
task-driven, multi-granular evaluation~\cite{zhou2026avgenbench}. Complementary
work studies minute-scale generation, Foley synthesis, decoupled
synchronization, identity, and multi-talker dialogue
~\cite{liu2026longavcompass,dixit2025foleybench,zhou2026avsyncbench,zhu2026omnihuman,zhou2026mtavgbench}.
Multimodal judges, instance-specific rubrics, and tool-grounded evidence improve
breadth~\cite{wang2025love,wei2026msavbench}. Unlike VABench~\cite{hua2025vabench}, AVBench~\cite{yang2026avbench},
T2AV-Compass~\cite{cao2025t2avcompass}, and
MTAVG-Bench~\cite{zhou2026mtavgbench}, HAVABench derives metrics from
recurring failures, gates omission separately from misalignment, and releases
every decision as a trace.

\section{HAVABench}
\label{sec:havabench}

HAVABench converts recurring human-centric generation failures into
reproducible benchmark units. Each unit couples a prompt with a tested
capability, allowed evaluator modalities, observable questions, gates, and a
metric-specific route. The suite contains six dimensions, 20 metrics, and
1,328 balanced text-to-video (T2V) and text-image-to-video (TI2V) cases.
Figure~\ref{fig:havabench_overview} shows the coverage, while
Table~\ref{tab:metric_taxonomy} defines the capability and evidence used by
each metric.

\subsection{Fine-Grained Metrics and Evaluator Routes}
\label{sec:taxonomy}
\label{sec:questions}
\label{sec:routing}

Experts collect failures that are recurring, perceptually meaningful, and
separable from neighboring problems. Audio (A) and Video (V) measure
single-modality quality; AV, AT, and VT measure pairwise relations; and AVT
tests joint constraints. Each metric targets a concrete capability rather than
unrestricted overall quality. Inclusion rule: a criterion enters when its
failure is observable in human-centric audio-video generation and its evidence
fits within the shortest native clip; this admits both human-specific criteria
and the scene, object, text, and camera properties that co-occur in such clips.

We use Qwen3-Omni as a unified baseline over all metrics. Final routes select
evidence extractors by metric: Qwen3-Omni handles audio and general multimodal
perception, Qwen3.5 provides high-resolution visual and temporal observations
and transcript-semantic comparison, and narrow specialists measure ASR
recovery, lip offset, active-speaker tracks, or event onsets. These extractors
return structured observations rather than interchangeable scalar scores. A
predeclared policy converts the observations to A/B/C (2/1/0), where A means
the capability is clearly satisfied, B a minor or partial failure, and C a
failure; missing core evidence triggers a hard gate before secondary quality
checks. Inputs
are isolated by dimension: audio metrics receive audio, video metrics receive
muted video, and cross-modal metrics receive only the modalities they test.
Full questions and routes appear in the supplement.

Routes take one of three forms. MLLM-led routes handle open semantic
judgments; specialist-led routes handle measurements that directly match a
metric; and evidence-guided routes use specialists to establish facts such as
presence, timing, lexical recovery, or coverage before a metric-specific policy
evaluates the remaining relation. For example, ASR can recover what was spoken
without deciding whether it fits the requested scene. We never globally
average heterogeneous MLLM and specialist scores.

Every relational route retains three outputs: a premise status, a relation
judgment conditioned on premise passage, and an end-to-end joint label. Missing
requested content fails the premise and maps the joint label to C; if the
premise passes, a relation can still receive C because of incorrect ownership,
binding, order, or timing. These outcomes share severity but carry different
failure codes, separating omission from alignment error. Partial satisfaction
maps to B, while A requires all essential checks. If a specialist cannot run
because its own technical precondition is unavailable, the evidence is marked
missing and a declared fallback is used rather than assigning zero. Released
traces retain the premise status, conditional relation, questions, evidence,
gates, coverage, fallbacks, and joint score.

\subsection{Metric-Driven Prompt Construction}
\label{sec:prompts}

Prompt construction starts from a content recipe rather than free-form
generation. To obtain broad coverage, we first collect the event and scene
categories represented in VGGSound~\cite{chen2020vggsound} and
AudioSet~\cite{gemmeke2017audioset}. After download and media validation, the
source pools contain 2,529 VGGSound videos and 1,909 AudioSet videos. We use
these pools only to derive categories and co-occurrence recipes. Experts convert
them into controllable factors and metric-specific quotas so common indoor
speech does not dominate uncommon roles, actions, languages, interfaces, or
multi-person interactions.

Candidate families vary one meaningful condition at a time. We remove
duplicates, ambiguous or incompatible requirements, and events that cannot be
judged within the clip. The final 1,328 prompts comprise 664 T2V and 664 TI2V
cases, ranging from canonical cases to occlusion, multiple speakers, ordered
events, dense constraints, and uncommon combinations. Detailed recipes,
filters, and family statistics are provided in the supplement.

Each recipe separates the target factor from controlled context. For example,
speaker-attribution prompts vary participant count and turn order while keeping
speakers visible, and camera-control prompts preserve spatial anchors.
Difficulty increases through occlusion, faster transitions, more participants,
or denser constraints only when the evidence remains observable within the
shortest native clip. Canonical cases remain beside harder variants so a model
failure can be separated from a uniformly infeasible prompt.

\subsection{Expert-Supervised Evaluator Search}
\label{sec:autoresearch}

Figure~\ref{fig:autoresearch} separates fixed expert decisions from automated
search and calibration, which we refer to as constrained autoresearch. Experts
first define the capability, observable evidence, allowed
modalities, and metric boundary. On development outputs, the agent compares
candidate evaluator models, prompts, parameters, specialist evidence, question
decompositions, and gates against human-labeled route-search data. A separate
internal-validation split compares the selected route with the unified
baseline; the exact protocol is reported in the supplement. The human labels
are gold observations for this search: the objective is to recover the same
visible or audible phenomenon and failure, rather than to maximize separation
between generators.

Human experts accept a proposal only when it keeps the metric unchanged,
improves observability, and remains feasible; score separation alone is
insufficient. The loop may revise the judge prompt, extractor, threshold, or
gate, but not the capability. Disagreements may expose an evaluator error, an
ambiguous rubric, or an incorrect human label. Once a labeled item informs a
revision, it remains development data. The final prompt, question, extractor,
and policy bundle is frozen before full benchmark scoring.

Prompt search diagnoses ambiguity, duplication, missing evidence, and
infeasible timing; evaluator search compares MLLMs, media sampling, specialist
tools, prompts, thresholds, and gates. Human agreement, failure recall,
coverage, and evidence usefulness determine acceptance, not model separation
alone. At freeze time, prompts, questions, model versions, modality inputs,
gates, score mappings, and fallbacks are versioned together. The reported human
study provides route-search and internal-validation evidence rather than an
external held-out generalization test.

\section{Experiments}
\label{sec:experiments}

Our experiments address three questions: (1) how closely does the final
HAVABench evaluator agree with human labels compared with a unified
Qwen3-Omni baseline; (2) what capability profiles does HAVABench reveal across
current generators; and (3) which model- and evaluator-side failures explain
the observed scores?

\begin{table}[t]
\centering
\caption{\textbf{Route-search ablation against human labels (evaluator
development).} We compare the unified baseline, two generic ways to add
specialist evidence, and the metric-specific calibrated route. Each cell is
accuracy/Macro-F1/$\kappa_w$; both splits belong to evaluator development, with
sizes and protocol reported in the supplement. This is a route-design ablation;
the deployed frozen routes are evaluated separately in
Section~\ref{sec:deployed_audit}.}
\label{tab:human_alignment}
\begingroup
\footnotesize
\setlength{\tabcolsep}{2.6pt}
\begin{tabular}{@{}lcc@{}}
\toprule
\textbf{Route} & \textbf{Development} & \textbf{Internal val.} \\
\midrule
Qwen3-Omni & 0.417/0.388/0.176 & 0.550/0.496/0.426 \\
Evidence-prompted Qwen & 0.417/0.396/0.202 &
0.500/0.404/0.457 \\
Equal-score fusion & 0.467/0.463/0.160 & 0.350/0.344/0.345 \\
HAVABench route & \textbf{0.750/0.734/0.656} &
\textbf{0.700/0.614/0.724} \\
\bottomrule
\end{tabular}
\endgroup
\end{table}

\begin{table*}[t]
\centering
\caption{\textbf{Metric-level end-to-end joint scores under frozen routes.} Columns are ordered within source groups by the equal-weight 20-metric macro; A/B/C map to 100/50/0 and bold marks row maxima.}
\label{tab:havabench_main_results}
\begingroup
\scriptsize
\setlength{\tabcolsep}{2.2pt}
\renewcommand{\arraystretch}{1.0}
\resizebox{\textwidth}{!}{%
\begin{tabular}{@{}c >{\raggedright\arraybackslash}p{4.2cm} *{8}{>{\centering\arraybackslash}p{1.15cm}}@{}}
\toprule
\multicolumn{10}{@{}c@{}}{\modelgroupgradient} \\
\cmidrule(lr){3-7}\cmidrule(lr){8-10}
\textbf{Dim.} & \textbf{Metric} & \makecell{\textbf{Magi-}\\\textbf{Human}} & \textbf{Ovi} & \textbf{MOVA} & \textbf{NAVA} & \makecell{\textbf{LTX-Video}\\\textbf{2.3}} & \makecell{\textbf{Seedance}\\\textbf{2.0}} & \makecell{\textbf{Veo}\\\textbf{3.1 Fast}} & \makecell{\textbf{Wan}\\\textbf{2.7}} \\
\midrule
A & A1 Speech Naturalness & 36.1 & 32.9 & 71.4 & 23.1 & 54.2 & \textbf{83.3} & 50.0 & 58.3 \\
A & A2 Timbre Correctness & 59.4 & 62.5 & 92.9 & 53.1 & 87.5 & \textbf{100.0} & \textbf{100.0} & 83.3 \\
\midrule
V & V1 Temporal Consistency & \textbf{100.0} & 97.9 & 89.3 & 93.8 & 95.8 & \textbf{100.0} & \textbf{100.0} & \textbf{100.0} \\
V & V2 Structural Integrity & 95.8 & 91.7 & 57.1 & 85.8 & 18.3 & \textbf{100.0} & \textbf{100.0} & \textbf{100.0} \\
V & V3 Motion Continuity & 79.2 & 77.1 & 28.6 & 63.5 & 70.8 & 83.3 & \textbf{100.0} & \textbf{100.0} \\
\midrule
AV & AV1 Lip Sync & 94.2 & 75.0 & \textbf{100.0} & 91.7 & 69.2 & 83.3 & \textbf{100.0} & \textbf{100.0} \\
AV & AV2 Speaker Attribution & 8.3 & 11.5 & 10.7 & 25.0 & 9.4 & \textbf{58.3} & 25.0 & 41.7 \\
AV & AV3 Action-Sound Sync & 12.5 & 2.6 & 7.1 & 9.9 & 9.9 & 0.0 & \textbf{16.7} & \textbf{16.7} \\
\midrule
AT & AT1 Text Recall & \textbf{54.2} & 30.6 & 42.9 & 23.6 & 31.9 & 33.3 & 41.7 & 50.0 \\
AT & AT2 Language Intelligibility & 38.9 & 29.2 & 21.4 & 13.9 & 63.9 & \textbf{75.0} & 50.0 & 16.7 \\
AT & AT3 Contextual Speech & 0.0 & 0.0 & 0.0 & 0.0 & 0.0 & 75.0 & \textbf{83.3} & 0.0 \\
\midrule
VT & VT1 Subject/Scene Grounding & 86.7 & 75.0 & 32.1 & 51.7 & 20.8 & \textbf{100.0} & \textbf{100.0} & 83.3 \\
VT & VT2 TI2V Scene Motion & 95.0 & \textbf{100.0} & 85.7 & 94.2 & 76.7 & \textbf{100.0} & \textbf{100.0} & \textbf{100.0} \\
VT & VT3 Prompt Following & 78.3 & 70.0 & 46.4 & 53.3 & 24.2 & \textbf{100.0} & 91.7 & 66.7 \\
VT & VT4 Camera Control & 75.0 & 64.6 & 46.4 & 79.2 & 52.1 & \textbf{100.0} & \textbf{100.0} & \textbf{100.0} \\
\midrule
AVT & AVT1 In-Video Text & 32.1 & 50.6 & 57.1 & 23.8 & 42.3 & \textbf{100.0} & 50.0 & 66.7 \\
AVT & AVT2 Format Fidelity & 13.2 & 20.1 & 14.3 & 13.9 & 20.8 & 91.7 & \textbf{100.0} & 16.7 \\
AVT & AVT3 Rare-Scene Coherence & 0.7 & 13.2 & 14.3 & 3.5 & 3.5 & \textbf{91.7} & 83.3 & 16.7 \\
AVT & AVT4 Dense Compliance & 28.3 & 23.8 & 17.9 & 14.6 & 18.3 & \textbf{58.3} & 25.0 & 41.7 \\
AVT & AVT5 UI/Screen Layout & 29.8 & 45.8 & \textbf{50.0} & 35.7 & 39.9 & \textbf{50.0} & \textbf{50.0} & \textbf{50.0} \\
\midrule
\textbf{All} & \textbf{20-metric macro} & 50.9 & 48.7 & 44.3 & 42.7 & 40.5 & \textbf{79.2} & 73.3 & 60.4 \\
\bottomrule
\end{tabular}
}
\endgroup
\end{table*}

\subsection{Experimental Setup}
\label{sec:exp_setup}

\paragraph{Generators and media.}
We evaluate four publicly available joint audio-video generators:
LTX-Video 2.3, MagiHuman, NAVA, and
Ovi~\cite{hacohen2026ltx2,chern2026magihuman,ji2026nava,low2025ovi}.
Each receives the complete suite and produces one native-length output per
prompt. We evaluate each complete native output without temporal resampling.
We use each model's native generation interface and
preserve the same semantic request across interfaces. The model-specific serialization,
version, inference settings, random seed when available, output path, and
media checksum are recorded in the release manifest. We additionally evaluate
MOVA~\cite{yu2026mova} and the proprietary Wan 2.7, Seedance 2.0, and Veo 3.1
Fast~\cite{alibaba2026wan27,bytedance2026seedance2,google2026veo} on balanced,
model-compatible subsets spanning all 20 metrics. Unsupported modes are
replaced only by unused prompts from the same metric, so these columns are
diagnostic rather than paired full-suite rankings. Exact subset sizes and
prompt identities are reported in the supplement.

\paragraph{Automatic evaluators.}
Qwen3-Omni~\cite{xu2025qwen3omni} supplies the common all-metric baseline.
Frozen routes instead extract metric-specific evidence with Qwen3-Omni,
Qwen3.5-35B-A3B~\cite{qwen2026qwen35}, or a narrow specialist and apply a
deterministic gate policy. Qwen3.5 is used for
high-resolution visual and temporal extraction and transcript-semantic
comparison; it is not treated as a raw-audio judge. For AVT routes, ASR,
language, OCR, and event specialists first convert the required audio or text
into structured evidence, which is gated with Qwen3.5's visual-semantic
observations. AT1 and AV1 are specialist-led and do not use an MLLM observation
in the final decision.
Audio-only and muted-video inputs are materialized before inference to enforce
the routes in Section~\ref{sec:routing}. Specialist pipelines are run only when
their preconditions are satisfied; an unavailable face, mouth, transcript, or
event track is marked as unavailable rather than assigned a score of zero.
Specialist evidence includes speech-quality, ASR, lip-sync, active-speaker,
and face-identity models
~\cite{reddy2021dnsmos,mittag2021nisqa,radford2023whisper,chung2016syncnet,liao2023lightasd,deng2019arcface}.
The exact model versions, frame and audio sampling settings, specialist
preconditions, gates, and score mappings are included in the supplementary
material.

\paragraph{Human-supervised evaluator development.}
We collect partial human gold annotations spanning all metrics and multiple
generators, divided into a route-search split and an internal validation split.
Three annotators independently answer one concise metric-specific A/B/C
question per video: A denotes clear satisfaction, B a minor or partial failure,
and C failure; a missing required person, action, sound, text, or interface is
C rather than a separate ``unjudgeable'' label. Generator identities are hidden,
order is randomized, and annotators receive only the modality permitted by the
metric. Majority vote defines the initial reference; ties and route
disagreements are resolved with saved evidence and expert supervision. The
60/20 split was fixed before search; thresholds used only the 60-item split,
and the 20-item split was scored once after freezing. Both splits belong to
evaluator development, so this is not an external held-out result. We report
exact-label accuracy, macro-F1 over A/B/C, and quadratically weighted $\kappa$;
annotation statistics are in the supplement.

\paragraph{Aggregation and uncertainty.}
Question labels are aggregated within a sample using the predeclared gates in
Section~\ref{sec:questions}. Sample scores are averaged within a metric. We report
all 20 metric scores as the primary diagnostic profile, six dimension scores
as compact summaries, and a six-dimension macro only as a secondary index. We
report prompt-level bootstrap 95\% confidence intervals for the 20-metric macro
and paired differences between models; we also report per-metric label
distributions (A/B/C) beside each mean in the supplement. Reported maxima are
descriptive point estimates rather than claims of statistical significance.

\subsection{Evaluator Agreement with Human Labels}
\label{sec:evaluator_reliability}

Before adjudication, 88.8\% of items have a two-of-three majority and 31.3\%
are unanimous. Mean pairwise exact agreement is 0.504 and quadratically weighted $\kappa_w$ is 0.386. Three-way ties are resolved by a fourth reviewer
from blinded media and questions. Label distributions, bootstrap intervals,
and per-metric agreement are in the supplement. Simply inserting specialist evidence into the Qwen prompt does not improve
exact accuracy (Table~\ref{tab:human_alignment}), while equal-score fusion is
unstable across splits. In the route-search ablation, the metric-specific
calibrated route improves accuracy over Qwen3-Omni by 33.3 points on
development and 15.0 points on internal validation. Selected-evidence and specialist-only analyses are in the supplement.

\paragraph{Deployed frozen routes on the audit.}
\label{sec:deployed_audit}
On the same audit, the frozen routes agree with the adjudicated reference
on 43/80 items (53.8\%) vs.\ 30/80 (37.5\%) for Qwen3-Omni; per-metric agreement
ranges 0/4--4/4; <3/4 diagnostic-only.

\begin{figure*}[!t]
\centering
\includegraphics[width=0.92\textwidth]{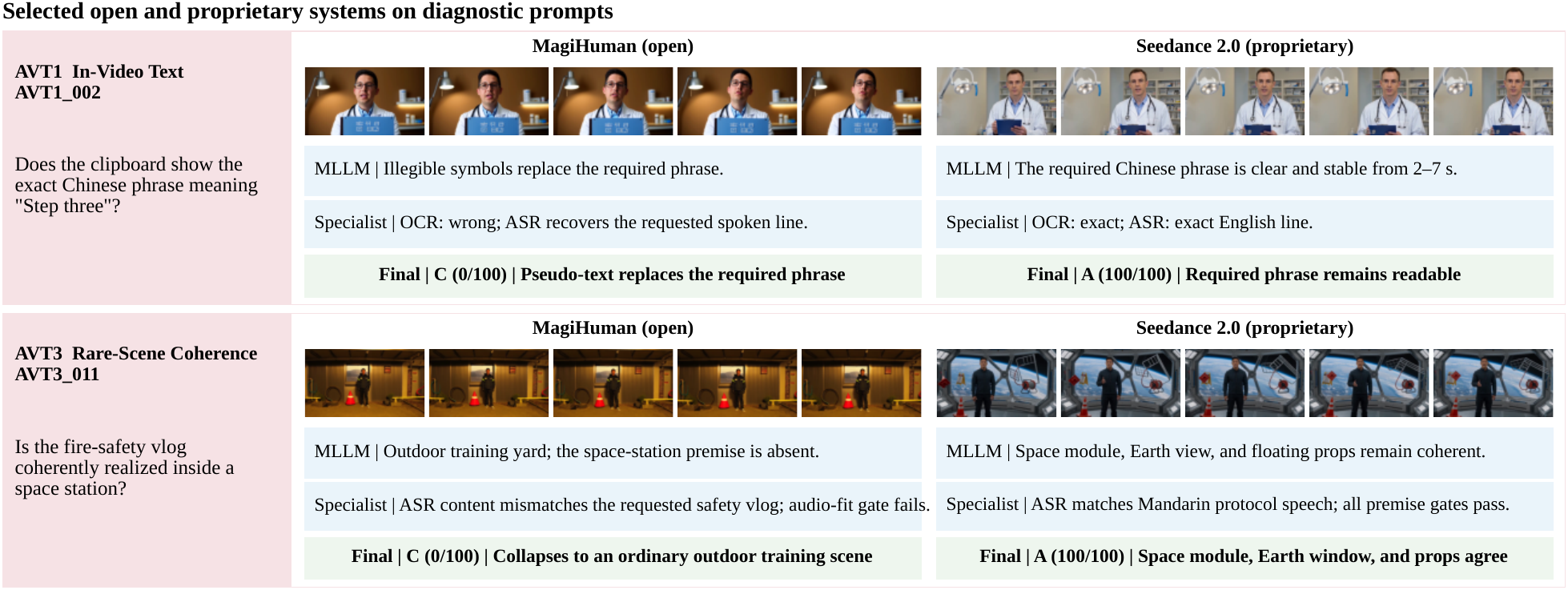}
\caption{\textbf{Selected open--proprietary comparison under identical prompts.}
MagiHuman and Seedance 2.0 are compared on in-video text consistency (AVT1) and
rare-scene coherence (AVT3). Each row shows five temporal samples per model,
the shared evaluation question, MLLM observation, specialist evidence, and
frozen-route score.}
\label{fig:qualitative_failures}
\end{figure*}

\subsection{Main Benchmark Results}
\label{sec:main_results}


The frozen-route snapshot yields distinct capability profiles. At the dimension level, LTX-Video 2.3 leads A (70.8) and AT (31.9); MagiHuman V (91.7) and VT (83.8); NAVA AV (42.2); Ovi AVT (30.7). Among the four full-suite models only, strict unique best-score counts across the 20 metric rows are LTX-Video 2.3 4, MagiHuman 9, NAVA 2, Ovi 4 (Table~3 bolds row maxima over all eight systems). The top-two and bottom-two sets are stable across aggregations, though the order within each pair flips; we report sets, not ranks (Table~\ref{tab:havabench_main_results}; Figure~\ref{fig:model_profiles}).

Table~\ref{tab:havabench_main_results} reports one predeclared final score per metric. We do not average an MLLM score with every available specialist score: Table~\ref{tab:metric_taxonomy} specifies which signal is primary, which is a hard gate, and which is auxiliary. Per-question judgments, specialist outputs, coverage, skipped-precondition counts, and the full matrix are reported in the supplement and manifests.

All full-suite videos receive usable frozen-route results. AT3 asks for relevant
scenario speech without a script; missing speech, wrong languages, instruction
echoes, and irrelevant content explain its low open-model scores. AV2 and AV3 first require the requested speakers, actions, and sounds
before checking ownership or timing; missing premises and onset mismatch
therefore produce low scores rather than weak partial credit. AVT3 similarly
fails when an uncommon scene collapses to a generic setting. Conversely,
proprietary subset rows saturate because only a small subset is observed; we
treat these floor and ceiling patterns as diagnostics.


\paragraph{Architecture- and data-oriented hypotheses.}
LTX-Video 2.3 (asymmetric streams with cross-attention)~\cite{hacohen2026ltx2}
leads A and AT; MagiHuman's single-stream
Transformer~\cite{chern2026magihuman} leads V and VT but trails on AT3 and AV;
NAVA's long-tail sound limitation~\cite{ji2026nava} and Ovi's matched
diffusion towers~\cite{low2025ovi} coincide with weak AV3 and strong AVT
profiles, respectively. These associations are hypotheses, not causal claims:
proprietary data and architectures are hidden, so subset advantage is
attributed to the complete systems.

\IfFileExists{sec/generated_extension_results_narrative.tex}{%
\paragraph{Model-compatible extension subsets.}
MOVA and the proprietary systems are evaluated on balanced subsets spanning all metrics under the same frozen routes. Their 20-metric macros are MOVA 44.3, Wan 2.7 60.4, Seedance 2.0 79.2, Veo 3.1 Fast 73.3. Because unsupported input modes are replaced only by same-metric prompts, these columns are diagnostic rather than paired full-suite rankings; exact sizes and prompt identities are reported in the supplement.
}{}

\subsection{Evaluator Evidence Analysis}
\label{sec:evaluator_analysis}

\paragraph{MLLM and specialist evidence.}
The useful operation is metric-specific: specialists establish presence,
timing, identity, or lexical recovery, while a declared policy applies hard
gates and leaves semantic decisions to the appropriate MLLM.

\paragraph{Limitations.}
Human agreement is measured only within evaluator development; unseen-generator
validation remains open. Agreement is low for AT2, VT1, and A1; metrics with
fewer than three of four correct audit items are marked diagnostic-only.
Proprietary subsets are non-paired and diagnostic; associations are hypotheses.

\section{Conclusion}
\label{sec:conclusion}

We presented HAVABench, a failure-driven benchmark for human-centric joint
audio-video generation. Its 20 metrics tie recurring failures to targeted
prompts, modality-isolated routes, and premise gates, exposing generator
profiles that aggregate scores hide. Released per-decision traces let these diagnostics be audited and extended, and all metric definitions, prompts, routes, and traces are released. We hope the benchmark supports reproducible, failure-level evaluation of future generators and guide targeted improvements. Per-metric audit results are released with the benchmark.

\setlength{\bibsep}{0pt}
\renewcommand{\bibsection}{%
  \par\noindent\makebox[\columnwidth][c]{\large\bfseries\refname}%
  \par\nobreak\vskip 6pt%
}
\raggedbottom
\bibliography{main}

\end{document}